\documentclass[12pt]{article}

\usepackage{amsmath,amssymb}
\usepackage{graphicx}

\usepackage[]{natbib}
\usepackage{bookmark}

\usepackage{bm}
\usepackage{xcolor}

\usepackage{float}

\begin{document}

\begin{center}
{\bf \Large Bayesian Inference of the Latent States in 
Independent Cluster Processes }\\[0.5in]

M. N. M.\ van Lieshout $\mbox{}^{a,b}$ and
C.\ Lu $\mbox{}^{c}$\\[0.2in]

$\mbox{}^a$
CWI, P.O. Box 94079, NL-1090 GB Amsterdam, The Netherlands  \\ [0.1in]

$\mbox{}^b$
Department of Applied Mathematics,
University of Twente, \\
P.O. Box 217, NL-7500 AE Enschede, The Netherlands \\ [0.1in]

$\mbox{}^c$
School of Mathematics and Statistics,
Central South University, \\
No. 932 South Lushan Road, Changsha, Hunan 410083,  China
\end{center}

\bigskip

\begin{abstract}
Spatial and spatio-temporal cluster processes have been studied extensively, most\-ly 
under the assumption that the cluster centres, the offspring points, or both, are
Poisson processes due to the tractability of its probability density function. However, such assumptions may fail to capture the complexities present in real-world data. In this paper, we propose a Bayesian inference framework for independent cluster processes that relaxes the Poisson assumptions for both cluster centres and offspring points. Our work is motivated by an arson fire data set, for which we construct a model featuring a regular prior for the cluster centres, a shifted-Poisson distribution for the number of offspring points and a Gaussian offspring scatter distribution. We develop a tailor-made Markov chain Monte Carlo algorithm to sample cluster states, discuss the convergence of our approach and validate its effectiveness through simulation and an application to the fire data. Our framework is quite flexible, accommodating a broad class of processes for cluster centres and offspring points, provided that their probability density functions have an analytical form up to normalisation. 
\end{abstract}

\noindent%
{\it Keywords:} Hierarchical modelling, Markov chain Monte Carlo inference, Spatio-temporal independent cluster processes.

\section{Introduction}
\label{sec:1}

Neyman--Scott processes have been widely used to model spatial and spatio-temporal clustered point pattern data, for example, in cosmology \citep{NeymScot58}, meteorology \citep{RodrCoxIsha87} and seismology \citep{Vere70}. Their definition consists of two layers. The first layer is a Poisson process for latent cluster centres, often referred to as parents. In the second layer, each cluster centre gives rise to a Poisson process of offspring points, independently of other cluster centres. Finally, the union of all offspring points forms the Neyman--Scott process. 

Due to the tractability of the probability density function of Poisson processes, statistical inference for Neyman--Scott processes has been well established, encompassing both frequentist and Bayesian approaches. The oldest frequentist technique is minimum contrast estimation \citep[Section~5.3]{Digg83}, which minimises the deviation between a theoretical and empirical summary statistic, such as Ripley's K-function or, as suggested by \citet{StoyStoy96}, the pair correlation function. Other approaches include maximising the Palm likelihood \citep{TanaOgatStoy08}, solving estimating equations and the use of composite likelihoods \citep{Guan06}. These methods can be combined \citep{ChoiSusaMetr21,MrkvMuskKube14, Waag07} and reparameterisation may improve robustness \citep{Baddetal22}. Bayesian inference for stationary and isotropic Neyman--Scott processes can be traced back to \citet{GuttThor12,KopeMrkv16,MollWaag07}, with extensions to inhomogeneous cluster centres \citep{MrkvMuskKube14} and to anisotropic clusters \citep{Dvoretal26}. Since the cluster centres are treated as nuisance parameters, a classic birth-death-move Metropolis--Hastings algorithm \citep{MollWaag04} suffices. Compared to frequentist approaches, Bayesian methods not only enable parameter estimation but also a more comprehensive 
inference.

A limitation of Neyman--Scott processes is the assumption that the parents form a Poisson process, which may cause an over-estimation of the number of clusters in Bayesian state estimation \citep{Lies94}. To address this issue, one may replace the Poisson parents with a regular point process, leading to the family of Cox cluster processes \citep{LiesBadd02}. For example, \citet{Lies94} considered nearest-neighbour Markov point processes \citep{BaddMoll89} for the parents. Under certain conditions, the resulting cluster process is also nearest-neighbour Markov \citep{BaddLiesMoll96}. A birth-and-death sampler was used for the posterior parent process, and a Metropolis--Gibbs algorithm was employed for the full posterior distribution of parents marked by their cluster. Restricting to regular, locally stable, fixed-range Markov models, more advanced coupling-from-the-past algorithms for sampling from the posterior distribution of cluster centres can be found in \citet[Part~I]{LawsDeni02}, a collapsed Gibbs sampling method in \citet{Wangetal24}. The model parameters can be fitted by the Monte Carlo expectation-maximisation or maximum likelihood method \citep{LiesBadd02}, or by minimum contrast based on a closed-form approximation of Ripley's $K$-function \citep{YauLoh12}.

\begin{figure}
\begin{center}
\includegraphics[width = 0.48\textwidth]{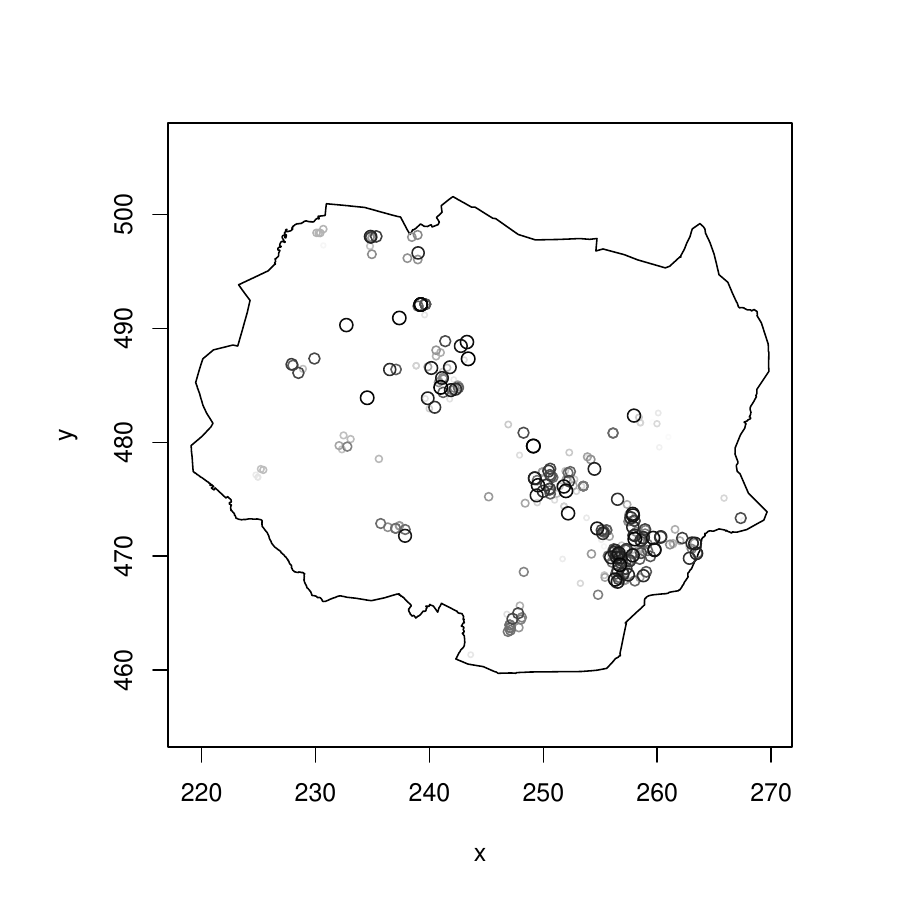}
\includegraphics[width = 0.48\textwidth]{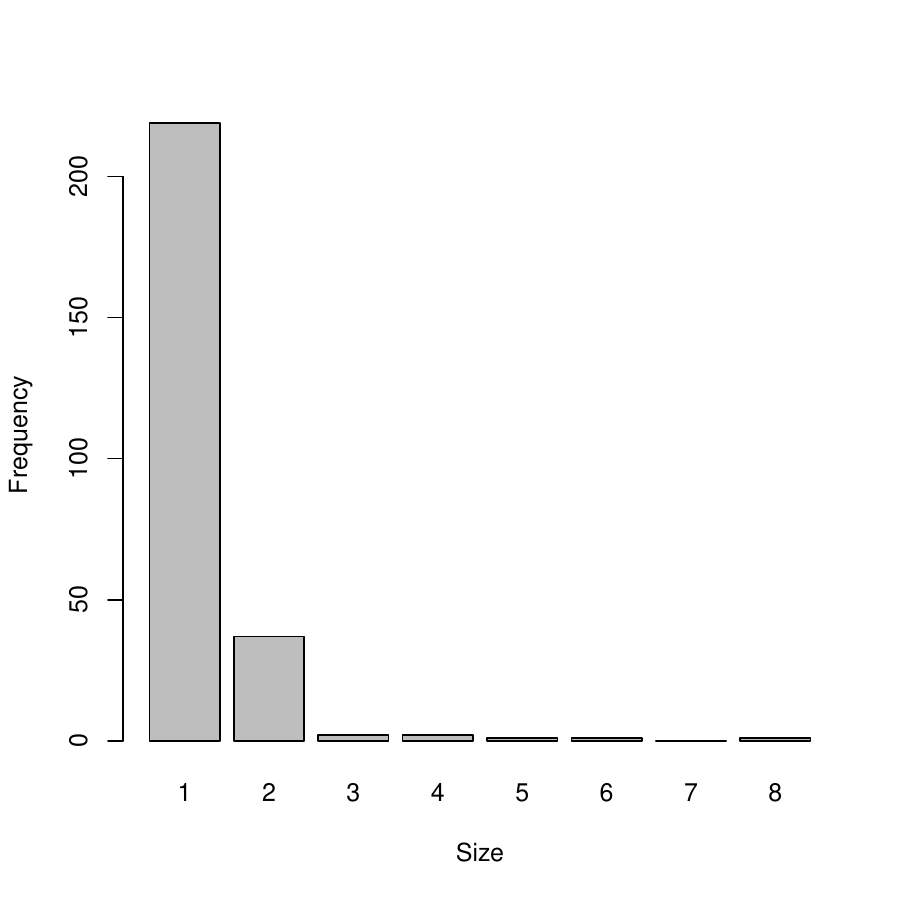}
\end{center}
\caption{Spatio-temporal plot of car arson incidents in the Twente region in the Netherlands (left) and frequencies of cluster sizes identified by police investigations (right). The spatial locations are measured in kilometres in the Amersfoort coordinate system. Time runs from 2017 (small, light grey rings) to 2021 (large, black rings).}
\label{fig:arsondata}
\end{figure}

Although the family of Cox cluster processes is flexible and convenient from a computational point of view, two key issues persist: (i) the Poisson assumption on offspring points in a cluster may not adequately capture the complexity of real data; (ii) when the pattern is close to
Poisson, model fitting procedures can become unstable and unreliable, as pointed out by \citet{Baddetal22}. As a motivating example, consider a data set consisting of 326 car arson fires that occurred in the Twente region in the Netherlands from 2017 to 2021. The left panel of Figure~\ref{fig:arsondata} plots their spatial locations and temporal marks, with larger, darker rings indicating more recent events. According to firefighters, car arson 
incidents are often driven by the activities of specific groups of individuals and tend to occur in clusters. A cluster can be identified once at least one incident has been reported. Due to this inherent positivity constraint, the number of offspring points in a cluster does not follow the Poisson distribution as in Cox cluster processes. Moreover, additional data from police investigations links fire incidents to known criminals, revealing that cluster sizes range from one to eight, with the frequencies displayed in the right panel of Figure~\ref{fig:arsondata}. It is particularly striking that there is a high proportion of single-event clusters. To model and analyse data sets such as those in Figure~\ref{fig:arsondata}, a more general framework -- independent cluster processes~\citep[p.~176]{DaleVere03}, where neither parents nor offspring points are restricted to Poisson processes -- is required. Additionally, a robust and adaptable inference method is essential to capture complex clustering structures present in data. 

The body of literature addressing inference for independent cluster processes seems quite small. \citet{Lies94} designed deterministic and stochastic algorithms to infer cluster information from complicated posterior distributions. \citet{SwaiClar11} proposed a Bayesian method to estimate the intensity function of a special class of independent cluster models whose parent process contains a single cluster only. More research has been carried out on Bayesian mixture models, which extend traditional finite mixture models \citep{EverHand81} by putting a prior distribution on the number of components  to discourage redundant ones \citep{MillHarr18,RichGree97}. Markov chain Monte Carlo techniques for statistical inference have also been developed \citep{Beraetal22,XieXu20}. Recently, in an application to crime data, \citet{Leeetal26} formulated a Dirichlet process mixture model to identify spatio-temporal clusters of offenses along a street network. Although Bayesian mixture models share some similarities with independent cluster processes, the latter class is better suited to modelling spatial or spatio-temporal point pattern data for two reasons: (i) the number of clusters in an independent cluster process is governed by the intensity function of the parent process, which can be tuned easily to the spatial or spatio-temporal domain of interest; (ii) point process models have a well-defined stochastic geometric structure, treating both cluster centres and their offspring as random patterns of interacting points, whereas mixture models assume independent samples drawn from component distributions whose weights and parameters are specified conditional on the centres.

In this paper, we study independent cluster processes in space and time and develop an empirical Bayesian approach for statistical inference on the latent states. The proposed method offers significant flexibility for introducing interactions between cluster centres and accommodating customised cluster structures, provided that their probability density functions have an analytical form, at least up to normalisation. In particular, for the arson fire data discussed earlier, we propose a shifted-Poisson distribution for the number of offspring points in each cluster. Compared to the classic birth-death-move Metropolis--Hastings algorithm, we introduce new types of move to explore the state space efficiently, as well as additional moves specially designed to address edge effects and sampling bias. We also conduct numerical experiments across various parameter settings to validate the effectiveness of our approach. 

The remainder of this paper is organised as follows. Section~\ref{sec:ICP} describes the hierarchical framework of independent cluster processes in detail. Section~\ref{sec:arsonmodel} presents a specific example that is suitable for the arson fire data. In Section~\ref{sec:inference}, we introduce the proposed Bayesian approach to infer the unobserved cluster
centres and their associated offspring in full generality. A simulation study is carried out in Section~\ref{sec:simu} to validate our  techniques, followed by an application to the fire data in Section~\ref{sec:arsondata}. The paper concludes with a summary and an outlook.

\section{Independent Cluster Processes}
\label{sec:ICP}

An independent cluster process can be formulated mathematically as a marked point process \citep[Section~6.3]{DaleVere03}. The ground process of points, representing cluster centres, may be a Markov point process \citep{Lies00,RiplKell77}, a nearest-neighbour Markov point process \citep{BaddMoll89}, or indeed any point process that admits a probability density function with respect to a unit-rate Poisson process. The mark kernel models the point pattern that forms the cluster conditional on a cluster centre, governing both the number of offspring points and their locations. We assume that the mark kernel also possesses a probability density function with respect to a unit-rate Poisson process. 

In what follows, we will first revisit the structures of the ground process and the mark kernel, respectively. Then, we integrate the two components to obtain the overall independent cluster model.

\subsection{The Ground Process}
\label{sec:ground}

We assume that the ground process, denoted by $X$,
is a point process defined on a compact space-time window $\mathcal{S^+}\subset \mathbb{R}^2\times \mathbb{R}$ that admits a probability density function $P_X(\cdot)$ with respect to a unit-rate Poisson process on $\mathcal{S^+}$. Write $\bm{\mathrm{x}} = \{\bm{x}_1,\dots,\bm{x}_n\}$ for a realisation of $X$ with $\bm{x}_i \in \mathcal{S^+}$ and $n\in \mathbb{N}_0$. Note that $n = 0$ corresponds to the empty configuration. We denote the collection of all realisations by $\exp[\mathcal{S^+}]$. 

As mentioned in Section~\ref{sec:1}, to avoid an overestimation of the number of clusters in analysing real data, it is useful to assume $X$ to be a regular point process. A common example is the pairwise interaction process \citep{RiplKell77}, which is characterised by a trend function $b_{\bm{\alpha}}(\cdot):\mathcal{S^+}\to \mathbb{R}^+$ and an interaction 
function $h_{\bm{\alpha}}(\cdot,\cdot):\mathcal{S^+}\times \mathcal{S^+}\to \mathbb{R}^+$, parameterised by the vector $\bm{\alpha}$. The trend function $b_{\bm{\alpha}}(\cdot)$ captures spatial and temporal heterogeneity, while the interaction function $h_{\bm{\alpha}}(\cdot,\cdot)$ is used to favour or discourage the joint occurrence of a pair of centres. In particular, $h_{\bm{\alpha}}(\cdot,\cdot) \leq 1$ implies that the ground process is regular. Upon collecting all contributions, the probability density function of $X$ reads
\begin{equation}
    P_{X}(\bm{\mathrm{x}})= C(\bm{\alpha})
    \prod_{i=1}^{n} b_{\bm{\alpha}}(\bm{x}_i)
    \prod_{1\leq k < l \leq n} h_{\bm{\alpha}}(\bm{x}_k,\bm{x}_l),
    \label{e:pairwise}
\end{equation}
where $C(\bm{\alpha})$ is a normalising constant.

\subsection{The Mark Kernel}
\label{sec:markkernel}

For an independent cluster process, each point in the ground process generates offspring independently according to a probability distribution that may depend on the parent, called the mark kernel. In our context, its construction must be handled with particular care to avoid sampling bias due to edge effects. 

Denote the mark of the cluster centred at $\bm{x}_i$ by $Y_i$ and define $Y_i$ on a window $\mathcal{S}\subset \mathcal{S}^+ \subset \mathbb{R}^2\times \mathbb{R}$ that is a strict subset of the parent space. Doing so allows a cluster centred outside $\mathcal{S}$ but within $\mathcal{S}^+$ to have offspring points falling inside $\mathcal{S}$. Let $\bm{\mathrm{y}}_i=\{\bm{y}_1,\dots,\bm{y}_{n_i}\}$ represent a realisation of $Y_i$ and note that $\bm{\mathrm{y}}_i \in \exp[\mathcal{S}]$. The probability density function of $Y_i$ with respect to a unit-rate Poisson process on $\mathcal{S}$ can be written as
\begin{equation}
    g(\bm{\mathrm{y}}_i|\bm{x}_i)
    =\exp(|\mathcal{S}|)P(n_i|\bm{x}_i)n_i!
     j_{n_i} ( \bm{\mathrm{y}}_i|\bm{x}_i),
    \label{e:clusterdensity}
\end{equation}
where $|\mathcal{S}|$ is the volume of $\mathcal{S}$, $P(n_i|\bm{x}_i)$ is the probability of observing $n_i$ points in $Y_i$ and $j_{n_i}( \cdot | \bm{x}_i)$ is a symmetric joint probability density function on $\mathcal{S}^{n_i}$. The factorial term corrects for the fact that the set $ \bm{\mathrm{y}}_i$ on the left-hand side of (\ref{e:clusterdensity}) is unordered, and the term $\exp(|\mathcal{S}|)$ serves as a normalising constant. When the offspring points are independent, 
\begin{equation}
    j_{n_i} ( \bm{\mathrm{y}}_i|\bm{x}_i) =
     \frac{\prod_{\bm{u}\in \bm{\mathrm{y}}_i} k(\bm{u}|\bm{x}_i)}
     {\left[\int_\mathcal{S}k(\bm{s}|\bm{x}_i)\mathrm{d}\bm{s}\right]^{n_i}}
    \label{e:janossy}
\end{equation}
for some kernel $k( \cdot | \bm{x}_i)$ describing the spatial and temporal spread of offspring points. 

In general, the probability mass function $P(\cdot|\bm{x}_i)$ and the joint probability density functions $j_n(\cdot|\bm{x}_i)$ can be chosen freely. For example, consider a cluster $Y_i$ with a total of $a_i$ offspring points in $\mathbb{R}^2\times \mathbb{R}$, where $a_i$ follows a probability mass function $f(\cdot)$. The probability of observing $n_i$ offspring points within $\mathcal{S}\subset \mathbb{R}^2\times \mathbb{R}$ can be calculated by noting that the cluster contains at least $n_i$ offspring points, with exactly $n_i$ of them falling in $\mathcal{S}$ and the remaining $a_i-n_i$ in the complement. Under the independence assumption (\ref{e:janossy}), summing over all possible values of $a_i$ leads to
\begin{equation}
    P(n_i|\bm{x}_i)=
    \sum_{a_i=n_i}^\infty f(a_i) {\binom{a_i}{n_i}   } 
       q(\bm{x}_i)^{n_i} \left[ 1 - q(\bm{x}_i) \right]^{a_i-n_i},
    \label{e:clustersize}
\end{equation}
where $q(\bm{x}_i)=\int_\mathcal{S} k(\bm{s}|\bm{x}_i) \mathrm{d}\bm{s}$. Upon substituting (\ref{e:clustersize}) into (\ref{e:clusterdensity}) and eliminating terms, 
\begin{equation}
    g(\bm{\mathrm{y}}_i|\bm{x}_i)=\exp(|\mathcal{S}|)
    \prod_{\bm{s}\in \bm{\mathrm{y}}_i} k(\bm{s}|\bm{x}_i) 
    \sum_{a_i=n_i}^\infty f(a_i) \frac{a_i!}{(a_i-n_i)!} \left[ 1 - q(\bm{x}_i) \right]^{a_i-n_i}.
    \label{e:clusterq}
\end{equation}
For Cox cluster processes, $f(\cdot)$ is a Poisson probability mass function with some mean $\mu>0$, and (\ref{e:clusterq}) can be simplified to 
\begin{equation}
    g(\bm{\mathrm{y}}_i|\bm{x}_i) =
    \exp[|\mathcal{S}|-\mu q(\bm{x}_i)] 
   \prod_{\bm{s}\in \bm{\mathrm{y}}_i} \left[ \mu k(\bm{s}|\bm{x}_i)
   \right].
    \label{e:Cox}
\end{equation}
Hence, $Y_i$ reduces to a Poisson process on $\mathcal{S}$ with intensity function $\mu k(\cdot|\bm{x}_i)$. A variation would be to allow the probability mass function $f(\cdot|\bm{x}_i)$ to be location dependent, for instance a Poisson distribution with a rate $\mu_i$ that depends on $\bm{x}_i$. Classic choices for $k(\cdot|\bm{x}_i)$ include the disc and the Gaussian kernels. The disc kernel is defined as $k(\bm{s}|\bm{x}_i)=1$ if the distance between $\bm{s}$ and $\bm{x}_i$ is within some specified range, and $k(\bm{s}|\bm{x}_i)=0$ otherwise. The Gaussian kernel reads 
\begin{equation}
    k(\bm{s}|\bm{x}_i)
    =\frac{1}{(2\pi)^{3/2}\mathrm{det}(\bm{\Sigma})^{1/2}}
    \exp\left[
     -\frac{1}{2}(\bm{s}-\bm{x}_i)^{\top}\bm{\Sigma}^{-1}(\bm{s}-\bm{x}_i)
    \right],
    \label{e:Gauss}
\end{equation}
where $\bm{\Sigma}$ is a spatio-temporal covariance matrix and $\mathrm{det}(\bm{\Sigma})$ is its determinant. 

In general, the joint probability density function $j_n(\cdot|\bm{x}_i)$ can allow for interactions between the points of $\bm{\mathrm{y}}_i$, for instance by a construction as in (\ref{e:pairwise}). It is worth emphasising that the inference framework in Section~\ref{sec:inference} would remain applicable, a testimony to its flexibility.

\subsection{The Independent Cluster Model}
\label{sec:clustermodel}

Combining the ground process and the mark kernel defined in Sections~\ref{sec:ground} and \ref{sec:markkernel}, we obtain the complete independent cluster model. 
Let $\{(\bm{x}_i,\bm{\mathrm{y}}_i)_{i=1}^n\}$ denote a realisation of the marked point process of cluster centres and their offspring. Each $(\bm{x}_i,\bm{\mathrm{y}}_i)$ then resides in $\mathcal{S}^+\times \exp[\mathcal{S}]$. Since the processes $Y_i$ are assumed to be conditionally independent given $\bm{\mathrm{x}}$, their joint conditional probability density function is simply $ \prod_{i=1}^{n} g(\bm{\mathrm{y}}_i|\bm{x}_i) $ with respect to the $n$-fold product of unit-rate Poisson processes defined on $\mathcal{S}$.

In an independent cluster process, only the union $U$ of all offspring points is observed, without any information regarding which cluster a point belongs to. Write $\bm{\mathrm{u}}=\{\bm{u}_1,\dots, \bm{u}_m\}$ for a realisation of $U$. It is important to note that different partitions of ${\bm{\mathrm{y}}_1, \ldots, \bm{\mathrm{y}}_{n}}$ can result in the same $\bm{\mathrm{u}}$. For ease of notation, we use a mapping $\phi_{\bm{\mathrm{x}}}:\{1,\dots, m\}\to \{1,\dots,n\}$ to assign an offspring point to its parent cluster. It uniquely specifies the marks $\bm{\mathrm{y}}_1, \ldots, \bm{\mathrm{y}}_n$ of 
the $\bm{{x}}_i$'s given $\bm{\mathrm{u}}$. The inverse can be used to collect the offspring points of the cluster centred at $\bm{x}_i$. By 
Lemma~23 in \citet{Lies94}, the conditional probability density of $\bm{\mathrm{u}}$ given $\bm{\mathrm{x}}$ is
\begin{equation}
    P_{U|X}(\bm{\mathrm{u}}|\bm{\mathrm{x}})=
    \exp(|\mathcal{S}|)
    \sum_{\phi_{\bm{\mathrm{x}}}}
       \prod_{i=1}^{n} \left[
         g\left(
         \bm{\mathrm{u}}_{\phi_{\bm{\mathrm{x}}}^{-1}(i)} | \bm{x}_i
         \right)
     \exp(-|\mathcal{S}|)\right]
    \label{e:forward}
\end{equation}
with respect to a unit-rate Poisson process on $\mathcal{S}$, where the sum is over all possible offspring assignments. Note that $\bm{\mathrm{u}}= \bm{\mathrm{u}}_{\phi_{\bm{\mathrm{x}}}^{-1}(1)}\cup\dots\cup \bm{\mathrm{u}}_{\phi_{\bm{\mathrm{x}}}^{-1}(n)}$. In the special case that $m=0$, no point needs to be assigned and 
\[
   P_{U|X}(\emptyset |\bm{\mathrm{x}}) = 
   \exp[(1-n)|\mathcal{S}|]
   \prod_{i=1}^{n} g(\emptyset | \bm{x}_i ).
\]
Moreover, if $n=0$ then $P_{U|X}(\emptyset | \emptyset ) = \exp(|\mathcal{S}|)$. The marginal probability density function of $\bm{\mathrm{u}}$ can be obtained by integrating over the ground process.

When the  $Y_i$'s are Poisson processes with intensity functions $\mu k( \cdot | \bm{x}_i)$ as in~(\ref{e:Cox}), the independent cluster process 
reduces to a Cox cluster process and
\begin{equation}
\begin{split}
    P_{U|X}(\bm{\mathrm{u}}|\bm{\mathrm{x}}) &=
    \exp(|\mathcal{S}|)\exp\left[
         - \mu \sum_{i=1}^{n} q(\bm{x}_i)
    \right]
    \prod_{\bm{s}\in \bm{\mathrm{u}}}
    \left[\sum_{i=1}^{n} \mu k(\bm{s}|\bm{x}_i)\right].
    \label{e:forwardCox}
\end{split}
\end{equation}
Note that (\ref{e:forwardCox}) does not depend on $\phi_{\bm{\mathrm{x}}}$, which greatly simplifies inference. Moreover, conditional on $X$, $U$ is a superposition of independent Poisson processes $Y_i$'s, which is again a Poisson process with intensity function $\sum_{i=1}^{n} \mu k(\cdot|\bm{x}_i)$. 

Bayesian inference for a general independent cluster process is based on the posterior distribution of the complete model
\begin{equation}
    P(\{( \bm{{x}}_i, \bm{\mathrm{y}}_i )_{i=1}^n\} | \bm{\mathrm{u}})
    = C( \bm{\mathrm{u}} ) 
    P(\bm{\mathrm{y}}_1, \dots, \bm{\mathrm{y}}_{n} | 
    \bm{x}_1, \dots, \bm{x}_{n}, \bm{\mathrm{u}})
    P_{U|X} (\bm{\mathrm{u}}|\bm{\mathrm{x}}) P_X(\bm{\mathrm{x}})
    \label{e:posteriorfull}
\end{equation}
with respect to a unit rate Poisson process on $\mathcal{S}^+$, independently marked according to the uniform distribution on the power set of $\bm{\mathrm{u}}$. Here, $C(\bm{\mathrm{u}})$ is a normalising constant and, for any feasible partition ${\bm{\mathrm{y}}_1}, \dots, \bm{\mathrm{y}}_{n}$
of $\bm{\mathrm{u}}$,
\begin{equation}
    P({\bm{\mathrm{y}}_1}, \dots, \bm{\mathrm{y}}_{n} | 
       \bm{x}_1, \dots, \bm{x}_{n}, \bm{\mathrm{u}})
    =\frac{
    \prod_{i=1}^{n} g\left( \bm{\mathrm{y}}_i | \bm{x}_i\right) 
    }{
    \sum_{\phi_{\bm{\mathrm{x}}}}
       \prod_{i=1}^{n} 
         g\left(\bm{\mathrm{u}}_{\phi_{\bm{\mathrm{x}}}^{-1}(i)} | \bm{x}_i\right)
    },
    \label{e:offspringallocation}
\end{equation}
cf.\ \citet{Lies94} or \citet{LiesBadd02}, 
provided that the denominator in (\ref{e:offspringallocation}) is positive, that is, $\bm{\mathrm{x}}$ and $\bm{\mathrm{u}}$ are compatible.

For simplicity, we suppressed the dependence on parameters throughout this section. In practice, however, there will be trend and interaction parameters $\bm{\alpha}$ in the ground process as well as intensity and shape parameters in the mark kernel, for instance $\mu$ and $\bm{\Sigma}$
in equations (\ref{e:Cox}) and (\ref{e:Gauss}), all of which need to be estimated.

\section{A Model for Arson Fire Data}
\label{sec:arsonmodel}

Building on the framework in Section~\ref{sec:ICP}, we construct a model for the arson fire data introduced in Section~\ref{sec:1}. First, we explain the data in more detail and conduct a preliminary analysis. Using the insights gained, we propose a model structure tailored to capture the specific characteristics of arson clusters and fire incidents.

\subsection{Cluster Formation}
\label{sec:arsoncluster}

\begin{figure}
\begin{center}
\includegraphics[width=0.52\textwidth]{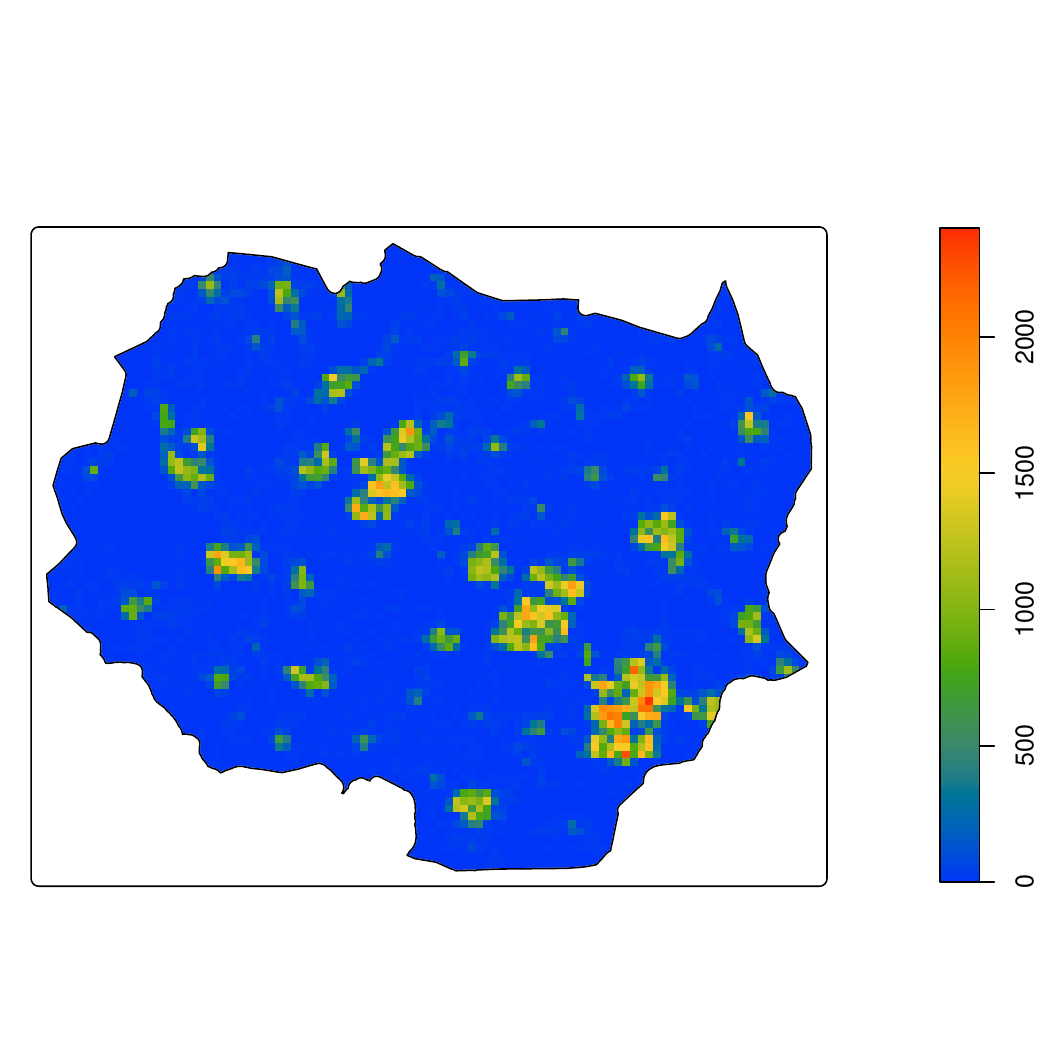}
\includegraphics[width=0.47\textwidth]{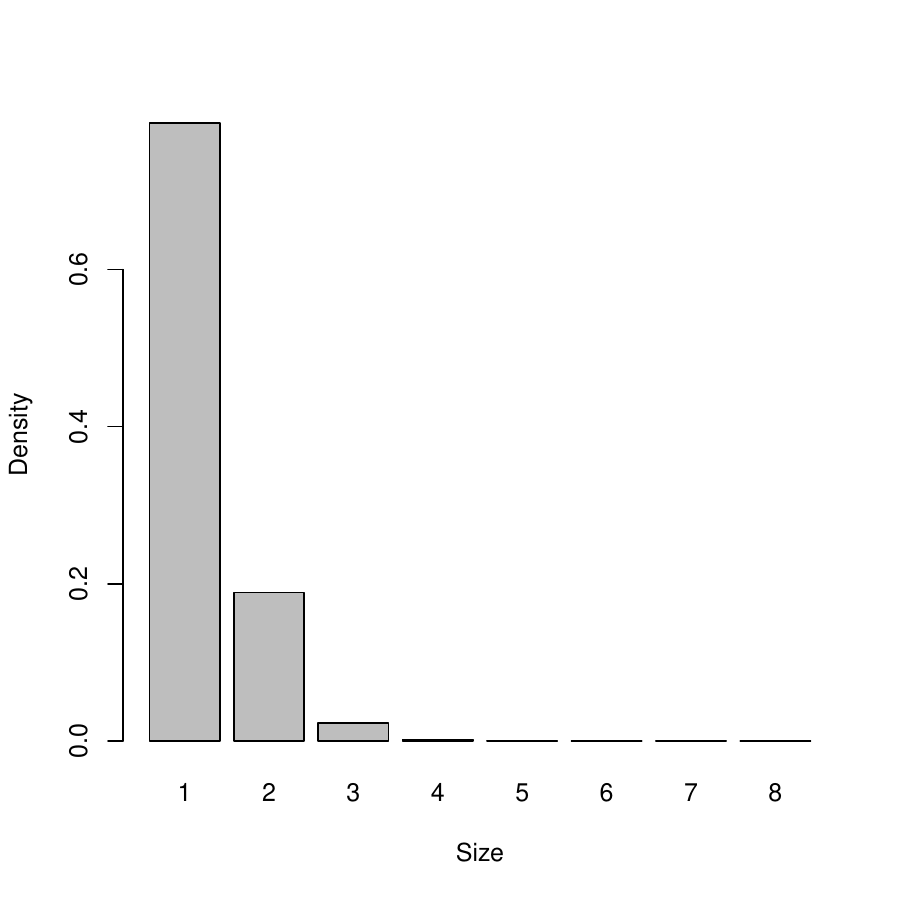}
\end{center}
\caption{Number of residents averaged over 2004--2019 per pixel of size $0.5$ km $\times$ $0.5$ km in Twente (left) and fitted shifted-Poisson distribution for cluster sizes over the frequencies displayed in the right panel of Figure~\ref{fig:arsondata} (right).}
\label{fig:covariate}
\end{figure}

As mentioned in Section~\ref{sec:1}, arson fires occur in clusters, driven by underlying activity centres of arsonists, where each cluster contains at least one incident. Comparing the left panels in Figures~\ref{fig:arsondata} and \ref{fig:covariate}, it is obvious that arson attacks are concentrated in 
densely populated areas. Moreover, most clusters are 
small and tight. 
For prevention purposes, it is important for firefighters to identify historical latent activity centres and predict future risk. A natural starting point is to consider a cluster process in which the parent points represent the latent centres of arson activities and the offspring points correspond to the observed fire incidents. However, the aforementioned features indicate the need for an independent cluster model instead of a Neyman--Scott or Cox cluster process. Since the clusters are mostly small, we ignore point interactions in a cluster and opt for a model of the form (\ref{e:clusterq}).

To capture the distribution of the number of fires in a cluster based on the data from police investigations, as displayed in the right panel of Figure~\ref{fig:arsondata}, we adopt a shifted-Poisson distribution, where the probability mass of $a\in \mathbb{N}$ is replaced by that of $a-1$ in the original Poisson distribution. Upon fitting  to the police data by maximum likelihood, we obtain the probability mass function shown in the right panel of Figure~\ref{fig:covariate} with an estimated rate parameter $\hat \mu=0.24$. Note that the shifted-Poisson distribution captures the pattern of cluster sizes well. 

To model the spread of fire incidents in arson clusters, we take Gaussian kernels for $k(\cdot|\bm{x}_i)$ with $i=1, \dots, n$. Furthermore,
we assume that  all kernels share the same covariance matrix and are separable and isotropic in the spatial and temporal domains. Specifically,
\begin{equation}
    k(\bm{s}|\bm{x}_i)
    =\frac{1}{(2\pi)^{3/2}\sigma_{s}^{2}\sigma_{t}}
    \exp\left[
   -\frac{1}{2\sigma_{s}^{2}}(\bm{s}_{s} -\bm{x}_{i,s})^{\top}
    (\bm{s}_{s}-\bm{x}_{i,s})
   -\frac{1}{2\sigma_{t}^{2}}(\bm{s}_{t}-\bm{x}_{i,{t}})^2\right],
    \label{e:GaussST}
\end{equation}
where $\sigma_{s}$ and $\sigma_{t}$ denote the spatial and temporal standard deviations, respectively, and we use the notation $(\bm{s}_{s}, \bm{s}_{t})$ to represent the coordinates of a space-time point $\bm{s} $.

Substituting $k(\cdot|\bm{x}_i)$ and the probability mass function $f(a) = \mu^{a-1} e^{-\mu}/(a-1)!$ with $\mu > 0$ and $a\in \mathbb{N}$ into (\ref{e:clusterq}), we obtain
\begin{equation}
    g(\bm{\mathrm{y}}_i|\bm{x}_i) = \exp[|\mathcal{S}|-\mu q(\bm{x}_i)]
    \frac{n_i+\mu\left[1-q(\bm{x}_i)\right]}{\mu}
    \prod_{\bm{s}\in \bm{\mathrm{y}}_i} \left[
        \mu k(\bm{s}|\bm{x}_i) \right].
    \label{e:arsoncluster}
\end{equation}
Recall that $n_i$ is the number of fires in the cluster at $\bm{x}_i$ that fall in $\mathcal{S}$. Indeed, even though each full cluster in our model contains at least one fire, this cluster may lie entirely outside $\mathcal{S}$. In this case, $n_i = 0$ and (\ref{e:arsoncluster})
reduces to 
\[
    g(\emptyset | \bm{x}_i ) = \exp[|\mathcal{S}|-\mu q(\bm{x}_i)]
    \left[1-q(\bm{x}_i)\right].
\]

\subsection{Bayesian Embedding}
\label{sec:full}

To complete our independent cluster model for the arson fire data, it remains to specify the probability distribution of the ground process. We consider a particular type of pairwise interaction process for the latent activity centres: an inhomogeneous modification of a spatio-temporal Strauss process~\citep{RensSark01,Stra75}. We assume that the trend function $b(\cdot)$ in (\ref{e:pairwise}) is log-linear in some covariates. Then, for $\bm{\mathrm{x}} =\{ (\bm{x}_{1,s},\bm{x}_{1,t}), \dots, (\bm{x}_{n,s},\bm{x}_{n,t}) \} \subset \mathcal{S}^+$,
\begin{equation}
    P_X(\bm{\mathrm{x}}) = C(\bm{\beta},\gamma)
    \prod_{i=1}^{n} \exp[\bm{\beta}^{\top}\bm{z}(\bm{x}_i)]
    \prod_{1\leq k<l \leq n} 
       \gamma^{1\{\|\bm{x}_{k,s}-\bm{x}_{l,s}\|<r_s; 
                   |\bm{x}_{k,t}-\bm{x}_{l,t}|<r_t\}},
    \label{e:inhompairwise}
\end{equation}
where $\bm{z}(\cdot): \mathcal{S}^+ \to \mathbb{R}^p$ denotes the covariate function, $\bm{\beta}$ is the corresponding vector of regression coefficients, $1\{\cdot\}$ is the indicator function and $C(\bm{\beta},\gamma)$ serves as the normalising constant. The model is well-defined whenever the interaction parameter $\gamma$ lies in $[0,1]$ \citep{KellRipl76}. Heuristically, the covariates govern the likelihood of an arson activity centre, the interaction term penalises the occurrence of close clusters. In particular, if $\gamma=1$, $X$ reduces to an inhomogeneous Poisson process; if $\gamma=0$, it is a hard-core process in which no two points lie closer than a distance of $r_s>0$ and $r_t>0$ in space and time. 

Plugging the mark kernel (\ref{e:arsoncluster}) into 
(\ref{e:forward}), the conditional probability density function of observing the offspring pattern 
$\bm{\mathrm{u}}$ given $\bm{\mathrm{x}}$ is 
\begin{equation}
\begin{split}
    P_{U|X}(\bm{\mathrm{u}}|\bm{\mathrm{x}})= 
   &\exp(|\mathcal{S}|)
   \exp\left[ - \mu \sum_{i=1}^{n} q(\bm{x}_i)\right]\times \\
   &\sum_{\phi_{\bm{\mathrm{x}}}}
   \prod_{i=1}^{n} \left\{
   \frac{
   n\left(  \bm{\mathrm{u}}_{\phi_{\bm{\mathrm{x}}}^{-1}(i)} \right)
   +\mu\left[ 1 - q(\bm{x}_i) \right]} 
   {\mu}
   \prod_{\bm{u}\in \bm{\mathrm{u}}_{\phi_{\bm{\mathrm{x}}}^{-1}(i)}}
     \left[ \mu k(\bm{u}|\bm{x}_i) \right]
     \right\},
    \label{e:arsonforward}
\end{split}
\end{equation}
where we write $n( \cdot )$ for cardinality. Moreover, applying the same specification to (\ref{e:offspringallocation}), the posterior offspring assignment probabilities are
\begin{equation}
    P\left(\bm{\mathrm{y}}_{1}, \dots,
           \bm{\mathrm{y}}_{n} | 
       \bm{x}_1, \dots, \bm{x}_n, \bm{\mathrm{u}}\right)
   \propto\prod_{i=1}^{n}\left\{
      \frac{n\left(\bm{\mathrm{y}}_{i}\right)
        +\mu\left[ 1 - q(\bm{x}_i) \right]}{\mu}
       \prod_{\bm{u}\in \bm{\mathrm{y}}_{i}}
         \left[ \mu k(\bm{u}|\bm{x}_i) \right]\right\}
    \label{e:allocation}
\end{equation}
for any feasible partition $\bm{\mathrm{y}}_{1}, \dots, 
 \bm{\mathrm{y}}_{n} $
of $\bm{\mathrm{u}}$, provided that $\bm{\mathrm{x}}$ and $\bm{\mathrm{u}}$
are compatible.
The posterior distribution of the complete model then follows by combining (\ref{e:arsonforward})--(\ref{e:allocation}) with the ground process in (\ref{e:inhompairwise}) and plugging the results into equation (\ref{e:posteriorfull}).

\section{Statistical Inference}
\label{sec:inference}

Reversible jump Markov chain Monte Carlo (MCMC) algorithms \citep{Gree95,Gree03} were developed to sample from models with a state space of varying dimension. This setting naturally applies to independent cluster processes, since both the number of cluster centres and the cluster sizes are unknown. For point process models in general, typical dimension-changing moves are the birth or, reversely, the death of a point, which form the basis of the classic Metropolis--Hastings sampler \citep{GeyeMoll94}. In our context, however, adjustments are necessary to accommodate the complex parent-offspring structure. 

In this section, we develop an empirical Bayesian approach to inferring the latent states in independent cluster processes. Recall that the posterior distribution (\ref{e:posteriorfull}) of the complete model is defined on a space of finite marked point patterns, in which each latent cluster centre carries an offspring pattern as its mark. Exploring this space efficiently requires moves that modify the configuration of cluster centres, the offspring assignment mapping, or both. To this end, we propose a reversible jump MCMC sampler for (\ref{e:posteriorfull}) by introducing tailor-made moves and embedding them into a Metropolis--Hastings framework.

It is worth emphasising that, by construction, the resulting Markov chain satisfies detailed balance. Moreover, in all types of move, we work with a general independent cluster model: the proposal probabilities and Hastings ratios do not assume any specific form for the ground process and the mark kernel, allowing the sampler to adapt easily to various parent and offspring structures. Since the mark kernels discussed so far are strictly positive, we assume for convenience that  $g(\cdot|\bm{x}_i) > 0$.

\subsection{Tailor-made MCMC Moves}
\label{sec:tailor-made_MCMC_moves}

\paragraph{Merging and splitting clusters:} To change the number of cluster centres, the classic birth-and-death moves cannot be applied directly as, for example, the offspring points of a deleted cluster centre must be re-assigned. Instead, we propose adapted split and merge moves. Similar strategies were also employed in image analysis \citep{HurnRue97} and multiple object tracking \citep{Lies08}.

First, consider the merge move, which proceeds by randomly selecting two clusters, deciding the new location of the merged cluster and combining the offspring points from the two old clusters into the new one. Denote the observed offspring by $\bm{\mathrm{u}}$, the current pattern of centres by $\bm{\mathrm{x}}$ and write $\phi_{\bm{\mathrm{x}}}$ for the mapping that assigns offspring points to parents. Suppose that the two clusters selected for merging are $\bm{x}_k$ and $\bm{x}_l$, and that they are replaced by $\boldsymbol{\xi} \in \mathcal{S}^+$. Then, recalling (\ref{e:forward}) and (\ref{e:offspringallocation}), provided that $P_X(\bm{\mathrm x}) > 0$, the likelihood ratio is given by
\begin{equation}
    P^{L}_{\mathrm{merge}}(\bm{x}_k,\bm{x}_l,\bm{\xi}
       |\bm{\mathrm{x}},\phi_{\bm{\mathrm{x}}},\bm{\mathrm{u}})=
    \frac{P_X\left(
      (\bm{\mathrm{x}}\setminus\{\bm{x}_k,\bm{x}_l\})\cup\{\boldsymbol{\xi}\}
    \right)
        g\left( \bm{\mathrm{u}}_{\phi_{\bm{\mathrm{x}}}^{-1}(k)} \bigcup
        \bm{\mathrm{u}}_{\phi_{\bm{\mathrm{x}}}^{-1}(l)} |
       \boldsymbol{\xi}\right)}
    {P_X(\bm{\mathrm{x}}) \,
      g\left( \bm{\mathrm{u}}_{\phi_{\bm{\mathrm{x}}}^{-1}(k)} | \bm{x}_k\right)
      g\left( \bm{\mathrm{u}}_{\phi_{\bm{\mathrm{x}}}^{-1}(l)} | \bm{x}_l\right)
      \exp(-|\mathcal{S}|)},
    \label{e:Lmerge}
\end{equation}
where the additional term $\exp(-|\mathcal{S}|)$ in the denominator accounts for the dimension change. 

For the proposal probability, one would like to select clusters that are close. This can be achieved by choosing $\bm{x}_k$ uniformly at random, and then selecting one of the remaining cluster centres according to a probability distribution that favours those $\bm{x}_l$ near to $\bm{x}_k$, for instance by means of Gaussian weights. More formally, the proposal probability density function is 
\begin{equation}
    P^P_{\mathrm{merge}}(\bm{x}_k,\bm{x}_l,\bm{\xi}|
      \bm{\mathrm{x}},\phi_{\bm{\mathrm{x}}},\bm{\mathrm{u}})
  = \frac{ P\left(\boldsymbol{\xi}|\bm{x}_k,\bm{x}_l\right)
     w(\bm{x}_l|\bm{x}_k)}
  {n( \bm{\mathrm{x}} ) \sum_{i=1,i\neq k}^{n(\bm{\mathrm{x}} )} 
   w(\bm{x}_i|\bm{x}_k)}
    \label{e:Pmerge}
\end{equation}
provided there are at least two clusters; otherwise the current state is left unchanged. In (\ref{e:Pmerge}), $w(\cdot|\bm{x}_k)$ are positive weights and $P(\cdot|\bm{x}_k,\bm{x}_l)$ is a probability density function. In the sequel, we use a Gaussian kernel for $w(\cdot|\bm{x}_k)$ as in (\ref{e:GaussST}), with suitable spatial and temporal standard deviations (not necessarily equal to $\sigma_s, \sigma_t$). Additionally, for computational convenience, we set $\boldsymbol{\xi} = \bm{x}_k$ with probability one.

The reverse of merging is splitting. If the set of centres is empty, the current state is left unchanged. Otherwise, this move type consists of selecting a cluster $\bm{x}_k$ to split uniformly at random, generating new cluster centres $\bm{\xi}$ and $\bm{\eta}$ in $\mathcal{S}^+$ and distributing the offspring among them. If the assignment is also done uniformly at random,  the proposal probability density function takes the form
\[
    P^{P}_{\mathrm{split}}(\bm{x}_k,\boldsymbol{\xi}, \boldsymbol{\eta} |
    \bm{\mathrm{x}},\phi_{\bm{\mathrm{x}}},\bm{\mathrm{u}})=
    \frac{P(\boldsymbol{\xi}, \boldsymbol{\eta} | \bm{x}_k)}
    {n(\bm{\mathrm{x}})}
       \left( \frac{1}{2}\right)^{
       n\left(\bm{\mathrm{u}}_{\phi_{\bm{\mathrm{x}}}^{-1}(k)} \right)}.
\]
In the sequel, we take $\xi = \bm{x}_k$ and choose $\boldsymbol{\eta}$ according to a Gaussian distribution with mean $\bm{x}_k$ restricted to $\mathcal{S}^+$. The likelihood ratio is similar to (\ref{e:Lmerge}).

\paragraph{Shifting the location of a cluster centre:} A shift move selects a cluster centre, provided there is one, and adjusts its location, leaving the offspring untouched. When the set of cluster centres is empty, the current state is left unchanged. Denote the centre of the selected cluster by $\bm{x}_k$, with its offspring points represented by $\bm{\mathrm{u}}_{\phi_{\bm{\mathrm{x}}}^{-1}(k)}$, and denote the new centre location by $\bm{\xi} \in \mathcal{S}^+$. Provided that $P_X(\bm{\mathrm{x}}) > 0$, recalling (\ref{e:forward}) and (\ref{e:offspringallocation}), the likelihood ratio is
\[
    P^L_{\mathrm{shift}}(\bm{x}_k,\bm{\xi}|
       \bm{\mathrm{x}}, \phi_{\bm{\mathrm{x}}},\bm{\mathrm{u}} )
   = \frac{P_X\left((\bm{\mathrm{x}}\setminus\{\bm{x}_k\}) 
       \cup\{\boldsymbol{\xi}\}\right)
     g\left(\bm{\mathrm{u}}_{\phi_{\bm{\mathrm{x}}}^{-1}(k)} | \boldsymbol{\xi}\right)}
     {P_X(\bm{\mathrm{x}}) \,
     g\left(\bm{\mathrm{u}}_{\phi_{\bm{\mathrm{x}}}^{-1}(k)} |\bm{x}_k\right)}.
\]
For the proposal probability, we select a centre uniformly at random, so that the proposal probability density function is of the form
\begin{equation}
    P^P_{\mathrm{shift}}
    (\bm{x}_k,\bm{\xi}|\bm{\mathrm{x}},\phi_{\bm{\mathrm{x}}},\bm{\mathrm{u}})
    = \frac{P(\boldsymbol{\xi}|\bm{x}_k)}{n(\bm{\mathrm{x}})}.
\label{e:Pshift}
\end{equation}
For $P(\boldsymbol{\xi}|\bm{x}_k)$, we take a Gaussian distribution with mean $\bm{x}_k$  restricted to $\mathcal{S}^+$. 

\paragraph{Switching the cluster label of an offspring point:} This move type modifies a state by adjusting the label of an offspring point, provided there is one, while keeping all cluster centres unchanged. The procedure involves randomly selecting an offspring point, re-assigning it from its current cluster to a new one, if there is one, and updating the sets of offspring points for both clusters. Denote the selected offspring point by $\bm{u}_j$, and suppose that it is switched from its current cluster centred at $\bm{x}_k$ with $k=\phi_{\bm{\mathrm{x}}}(j)$ to the cluster centred at $\bm{x}_l$.  Then, the likelihood ratio, recalling (\ref{e:forward}) and (\ref{e:offspringallocation}), is
\begin{equation}
    P^L_{\mathrm{switch}}(\bm{u}_j, \bm{x}_l|
     \bm{\mathrm{x}},\phi_{\bm{\mathrm{x}}},\bm{\mathrm{u}})=
    \frac{ g\left(\bm{\mathrm{u}}_{
         \phi_{\bm{\mathrm{x}}}^{-1}( \phi_{\bm{\mathrm{x}}}(j))}
      \setminus \{\bm{u}_j \}| \bm{x}_{\phi_{\bm{\mathrm{x}}}(j)}\right)
          g\left(\bm{\mathrm{u}}_{
         \phi_{\bm{\mathrm{x}}}^{-1}( l)} \cup \{\bm{u}_j \}| \bm{x}_l\right)}
    {
          g\left(\bm{\mathrm{u}}_{ 
         \phi_{\bm{\mathrm{x}}}^{-1}( \phi_{\bm{\mathrm{x}}}(j))}
          | \bm{x}_{\phi_{\bm{\mathrm{x}}}(j)}\right)
          g\left(\bm{\mathrm{u}}_{ \phi_{\bm{\mathrm{x}}}^{-1}( l)} | \bm{x}_l\right)
    }.
    \label{e:Relabel}
\end{equation}
As for the merge move, it is important to choose the new cluster centre close to the current one. Hence, we take the proposal probability
\begin{equation}
    P^P_{\mathrm{switch}}(\bm{u}_j, \bm{x}_l |
       \bm{\mathrm{x}},\phi_{\bm{\mathrm{x}}},\bm{\mathrm{u}})
  = \frac{ w(\bm{x}_l|\bm{u}_{j })
        1\{ l \neq \phi_{\bm{\mathrm{x}}}(j) \}}
        {n( \bm{\mathrm{u}} ) 
      \sum_{i=1,i\neq \phi_{\bm{\mathrm{x}}}(j)}^{n( \bm{\mathrm{x}})} 
      w(\bm{x}_i|\bm{u}_{j})}
    \label{e:Pswitch}
\end{equation}
provided that there are at least two clusters; otherwise the current state is left unchanged. In the sequel, we also use a Gaussian kernel for $w(\cdot|\bm{u}_j)$ as in (\ref{e:GaussST}), with suitable spatial and temporal standard deviations (not necessarily equal to $\sigma_s, \sigma_t$). 

\paragraph{Adding and deleting a cluster at the boundary:} A crucial practical consideration is that a cluster centre located outside the observation window $\mathcal{S}$ may produce children within $\mathcal{S}$, as discussed in Section~\ref{sec:markkernel}. Conversely, a parent in $\mathcal{S}$ may have all its offspring outside this window. To account for such edge effects, we propose additional move types that introduce empty clusters near the boundary of the observation window and, reversely, clean up empty clusters.

Let us first consider adding an empty cluster. This move type proceeds by randomly selecting a new cluster centre $\bm{\xi}$ and setting its mark to $\emptyset$.  Provided that $P_X(\bm{\mathrm{x}}) > 0$, recalling (\ref{e:forward}) and (\ref{e:posteriorfull})--(\ref{e:offspringallocation}), the likelihood ratio is 
\begin{equation}
    P^L_{\mathrm{add}}(\bm{\xi}|
   \bm{\mathrm{x}},\phi_{\bm{\mathrm{x}}},\bm{\mathrm{u}})
  =\frac{P_X(\bm{\mathrm{x}}\cup\{\boldsymbol{\xi}\})
   g(\emptyset|\boldsymbol{\xi})}{
    P_X(\bm{\mathrm{x}})\exp(|\mathcal{S}|)}.
    \label{e:Lbirth}
\end{equation}
For the proposal density function, in the sequel, we take $P^P_{\mathrm{add}}(\bm{\xi}|\bm{\mathrm{x}},\phi_{\bm{\mathrm{x}}},\bm{\mathrm{u}}) = 1/(|\mathcal{S}^+ \setminus \mathcal{S}|)$ with respect to Lebesgue measure on the exterior border region $\mathcal{S}^+ \setminus \mathcal{S}$, but one could also take an erosion of $\mathcal{S}$ into account.

Reversely, empty clusters may die. To maintain detailed balance, we delete only those in the set to which $P^P_{\mathrm{add}}(\cdot|\bm{\mathrm{x}},\phi_{\bm{\mathrm{x}}},\bm{\mathrm{u}})$ assigns positive mass. In the sequel, we choose the cluster to die uniformly among the candidates, which leads to the proposal probability  
\begin{equation}
    P^{P}_{\mathrm{delete}}( \bm{{x}}_k |
   \bm{\mathrm{x}},\phi_{\bm{\mathrm{x}}},\bm{\mathrm{u}})
  =\frac{ 1\left\{ \bm{x}_k \in \mathcal{S}^+ \setminus \mathcal{S}; 
      \bm{\mathrm{u}}_{\phi_{\bm{\mathrm{x}}}^{-1}(k)} = \emptyset \right\} }
   {n\left( \left\{ \bm{x}_i\in \bm{\mathrm{x}} \cap \mathcal{S}^+ \setminus \mathcal{S}: 
   \bm{\mathrm{u}}_{\phi_{\bm{\mathrm{x}}}^{-1}(i)} = \emptyset \right\} \right)}
    \label{e:Pdelete}
\end{equation}
provided that the denominator is non-zero. Otherwise, the current state is left unchanged. The likelihood ratio can be calculated in analogy to (\ref{e:Lbirth}).

\subsection{The Metropolis--Hastings Algorithm}

To sample realisations from the posterior distribution (\ref{e:posteriorfull}) of the complete model, including both parents and corresponding clusters, given the union of all offspring, we combine the moves outlined in the previous paragraphs into a standard Metropolis--Hasting algorithm. Let $\bm{\tau}$ be the current state of the Markov chain. At each iteration, we first select the move type to be used with probability $P_{\mathrm{move}}$, for example, $1/6$ each. Then, for the selected move type, a random candidate state $\bm{\tau}^\prime$ is chosen, which is accepted according to the appropriate Hastings ratio given, with slight abuse of notation, by
\[
    A_{\mathrm{move}}(\bm{\tau}, \bm{\tau}^\prime) = 
     \frac{P^L_{\mathrm{move}}(\bm{\tau}, \bm{\tau}^\prime)
     P_{\mathrm{reverse(move)}}
    P^P_{\mathrm{reverse(move)}}(
       \bm{\tau}^\prime, \bm{\tau})}
    {P_{\mathrm{move}} P^P_{\mathrm{move}}(\bm{\tau}, \bm{\tau}^\prime)}  
\]
if $P(\bm{\tau}^\prime | \mathrm{\bm{u}})P_{\mathrm{reverse(move)}}P^P_{\mathrm{reverse(move)}}(\bm{\tau}^\prime, \bm{\tau})<P(\bm{\tau} | \mathrm{\bm{u}}) P_{\mathrm{move}}P^P_{\mathrm{move}}(\bm{\tau}, \bm{\tau}^\prime)$, and one otherwise.

\subsection{Convergence of the Markov Chain}
 
Define $\mathcal{T} = \{ \bm{\tau}: P( \bm{\tau} | \mathrm{\bf{u}}) > 0 \}$. Note that when the Markov chain starts in $\mathcal{T}$, it stays in this set almost surely. By construction, the Metropolis--Hastings algorithm above satisfies detailed balance on $\mathcal{T}$ with respect to the posterior distribution (\ref{e:posteriorfull}). Hence, $P(\cdot | \mathrm{\bf{u}})$ is an invariant probability distribution. Moreover, as $k\to\infty$, the $k$-step transition probabilities $P^k(\bm{\tau}, \cdot)$ converge in total variation to (\ref{e:posteriorfull}) from $P(\cdot | \bm{\mathrm u})$-almost all starting states $\bm{\tau}$ in $\mathcal{T}$, provided that the chain is $P( \cdot | \mathrm{\bf{u}})$-irreducible and aperiodic \citep[Proposition~7.7]{MollWaag04}. In this case, sample averages of test functions also converge almost surely to their posterior expectations \citep[Proposition~7.3]{MollWaag04}, except for starting states in some $P( \cdot | \bm{\mathrm u})$-null set.

\paragraph{Irreducibility:} As shown in \citet{RobeSmit94}, every proposed move within $\mathcal{T}$ has a positive acceptance probability when $P_{\mathrm{reverse(move)}}P^P_{\mathrm{reverse(move)}}(\bm{\tau}^\prime,\bm{\tau}) > 0 $ if and only if $P_{\mathrm{move}}P^P_{\mathrm{move}}(\bm{\tau}, \bm{\tau}^\prime) > 0$. Note that this holds for the choices made in Section~\ref{sec:tailor-made_MCMC_moves} under the condition that $P_{\mathrm{move}} > 0\Leftrightarrow P_{\mathrm{reverse(move)}} > 0$. By the invariance of $P(\cdot| \mathrm{\bm{\mathrm{u}}})$, it remains to establish $\psi$-irreducibility of our Markov chain for some non-zero measure $\psi$ on 
$\mathcal{T}$ \citep[Proposition~7.2]{MollWaag04}. 

First, consider the case when $\bm{\mathrm u}\neq\emptyset$. Then, every $\bm{\tau}\in \mathcal{T}$ contains at least one cluster. For $\bm{x}\in \mathcal{S}^+$, let $\bm{\tau}_{\bm{x}} = ( \{ \bm{x} \}, \bm{\mathrm{u}} )$ denote the state consisting of a single parent $\bm{x}$ to which all observed offspring are assigned. Write $\mathcal{C} = \{\bm{\tau}_{\bm{x}}:\bm{x}\in\mathcal S^+\}$ and set $\psi(F) = \int_{\mathcal{S}^+} 1\{\bm{\tau}_{\bm{s}}\in F\}\mathrm{d}\bm{s}$ for any measurable set $F\subset \mathcal{T}$. We assume that $X$ is locally stable with $P_X(\emptyset) < 1$, that $g(\cdot|\cdot)>0$, and that $P_{\mathrm{add}}$, $P_{\mathrm{delete}}$, $P_{\mathrm{switch}}$ and $P_{\mathrm{shift}}$ are strictly positive. We also impose a condition on shifts to the boundary region: for each parent $\bm{x}$ in the current configuration $\bm{\mathrm{x}}$, there exists a set $B\subset \mathcal{S}^+ \setminus \mathcal{S}$ of positive Lebesgue measure such that $P_X( (\bm{\mathrm x}\setminus \{ \bm{x} \})\cup \{ \boldsymbol{\xi} \}) > 0$ for all $\boldsymbol{\xi} \in B$. Under these assumptions, $\psi$ is non-zero and, for any measurable $F$ satisfying $\psi(F) > 0$, reaching it from any state in $\mathcal{T}$ reduces to reaching $\mathcal{C}$ and shifting the single parent. Indeed, for $\bm{\tau}_{\bm{x}}\in \mathcal{C}$, (\ref{e:Pshift}) gives
\begin{equation*}
\begin{split}
    P^1( \bm{\tau}_{\bm{x}}, F ) 
    & \geq P_{\rm{shift}} \int_{\mathcal{S}^+\setminus 
    \mathcal{S}} 
    P^P_{\rm{shift}}(\bm{x}, \boldsymbol{\xi} | \{ \bm{x} \}, \phi_{\{\bm{x}\}},
    \bm{\mathrm u}) A_{\rm{shift}}(\bm{\tau}_{\bm{x}},
    \bm{\tau}_{\boldsymbol{\xi}} ) 
    1\{ \bm{\tau}_{\boldsymbol{\xi}} \in F \} \mathrm{d}\boldsymbol{\xi} \\
    & = P_{\rm{shift}} \int_{\mathcal{S}^+\setminus\mathcal{S}} 
    P( \boldsymbol{\xi} | \bm{x} ) A_{\rm{shift}}(\bm{\tau}_{\bm{x}},
    \bm{\tau}_{\boldsymbol{\xi}} ) 
    1\{ \bm{\tau}_{\boldsymbol{\xi}} \in F \} \mathrm{d}\boldsymbol{\xi} > 0,
\end{split} 
\end{equation*}
recalling that $P( \boldsymbol{\xi} | \bm{x})$ is a Gaussian distribution centred at $\bm{x}$ and is therefore symmetric and positive.

For a general $ \bm{\tau} =  \{ (\bm{x}_i, \bm{\mathrm{y}}_i) \}_{i=1}^n\in\mathcal{T}$ with $n>1$, we may select one parent, use successive switches to assign all offspring to it and delete all other clusters. As an aside, when $P_{\rm{merge}} > 0$ and $P_{\rm{split}} > 0$, this can be done more efficiently by merging non-empty clusters. By (\ref{e:Pswitch}), each switch proposal has a positive probability and, by (\ref{e:Relabel}), its acceptance probability is also positive since $g(\cdot | \cdot) > 0$. Furthermore, under (\ref{e:Pdelete}), only empty clusters centred in $\mathcal{S}^+\setminus \mathcal{S}$ can be deleted. We therefore shift the centre of an empty cluster from $\bm{x}= \bm{x}_i$ to some $\boldsymbol{\xi}\in  \mathcal{S}^+\setminus\mathcal{S}$ and then delete it. Such a move has no influence on the offspring assignment mapping, and we write $\phi_{\bm{\mathrm{x}} \setminus \{\bm{x} \}}=\phi_{\bm{\mathrm{x}}}$ where $\bm{\mathrm{x}} = \{ \bm{x}_i \}_{i=1}^n$. The joint proposal density 
\[
P_{\rm{shift}} P^P_{\rm{shift}}(\bm{x}, \boldsymbol{\xi}| \bm{\mathrm{x} },
\phi_{\bm{\mathrm{x}}\setminus \{ \bm{x} \}}, \bm{\mathrm u})
P_{\rm{delete}} P^P_{\rm{delete}} ( \boldsymbol{\xi} | 
(\bm{\mathrm{x}} \setminus \{\bm{x} \}) \cup \{ \boldsymbol{\xi} \},
\phi_{\bm{\mathrm{x}} \setminus \{\bm{x} \}},
\bm{\mathrm u})
\]
is strictly positive, and the product of the corresponding acceptance probabilities 
\[
A_{\rm{shift}}(\bm{\tau}, 
(\bm{\tau} \setminus \{ (\bm{x}, \emptyset)\} ) 
\cup \{ (\boldsymbol{\xi}, \emptyset)\}) \, 
A_{\rm{delete}}( (\bm{\tau} \setminus \{ (\bm{x}, \emptyset) \} ) \cup \{ (\boldsymbol{\xi}, \emptyset)\}, 
\bm{\tau} \setminus \{ ( \bm{x}, \emptyset) \} )
\]
is also strictly positive. Note that positivity of the first term is ensured by the boundary condition while, for $\boldsymbol{\xi}\in B$, that of the second term follows from the local stability of $P_X(\cdot)$ and the positivity of $g(\cdot|\cdot)$. Integrating over $\mathcal{S}^+\setminus \mathcal{S}$ and combining with the one-step transition to $F$ then yields $\psi$-irreducibility.

Next, consider $\bm{\mathrm u}=\emptyset$. In this case, we may define $\psi$ to be the Dirac measure on the empty state. By the local stability assumption, we have $P_X(\emptyset)> 0$ and the empty state belongs to $\mathcal{T}$. Every cluster is empty and can be removed as above until a single one remains, say $\bm{\tau}_{\bm x} \in \mathcal{C}$. Finally, 
\begin{equation*}
\begin{split}
P^2(\bm{\tau}_{\bm{x}}, \emptyset) \geq 
P_{\rm{shift}} P_{\rm{delete}}
\int_{\mathcal{S}^+\setminus \mathcal{S}}
&P^P_{\rm shift}(\bm{x}, \boldsymbol{\xi} | \{\bm{x}\}, 
\emptyset, \emptyset) 
A_{\rm{shift}}( \bm{\tau}_{\bm{x}}, \bm{\tau}_{\boldsymbol{\xi}})\times\\
&
\times P^P_{\rm{delete}}(\boldsymbol{\xi}|\{\boldsymbol{\xi}\}, 
\emptyset, \emptyset) 
A_{\rm{delete}}( \bm{\tau}_{\boldsymbol{\xi}}, (\emptyset, \emptyset) ) 
\mathrm{d}\boldsymbol{\xi}>0
\end{split}
\end{equation*}
due to the boundary condition and the fact that $P_X(\cdot)$ is locally stable and $g(\cdot|\cdot)>0$. We conclude that the Metropolis--Hastings chain is $\psi$-irreducible.

\paragraph{Aperiodicity:} Recall that a switch attempt leaves the state unchanged when there is at most one parent. Given irreducibility, the sufficient conditions for aperiodicity are that $P_{\rm{switch}}>0$ and  $\mathcal{T}$ contains the empty configuration  or a state with a single parent. Alternatively, suppose that the add and delete moves have positive selection probabilities, and consider adding a point $\boldsymbol{\xi}\in \mathcal{S}^+ \setminus \mathcal{S}$ to the current parent configuration $\bm{\mathrm{x}}$. Then, usually, it is possible to find states for which the acceptance probability of such a move is smaller than one. For example, for the model with $P_X(\cdot)$ defined by (\ref{e:pairwise}) and $g(\cdot|\boldsymbol{\xi})$ given by(\ref{e:arsoncluster}), if the pairwise interaction function $h(\cdot, \cdot) \leq 1$ and $P^P_{\rm{add}}( \cdot | \bm{\mathrm{x}}, \phi_{\bm{\mathrm{x}}}, \bm{\mathrm{u}} )$ is uniform on $\mathcal{S}^+\setminus \mathcal{S}$, the acceptance probability is bounded by 
\[
\frac{P_{\rm{delete}} b(\boldsymbol{\xi}) | \mathcal{S}^+\setminus \mathcal{S}|}
{P_{\rm{add}} \left[ 1 + n(\{ \bm{x}_i \in \bm{\mathrm{x}} \cap \mathcal{S}^+\setminus
\mathcal{S} : \bm{\mathrm{u}}_{\phi_{\bm{\mathrm{x}}}^{-1} (
i)} = \emptyset \} ) \right]}. 
\]
If this quantity is smaller than one for certain $\boldsymbol{\xi}$ and $\bm{\mathrm{x}}$, the birth proposal will be rejected with positive probability. In combination with irreducibility, this also suffices for aperiodicity.

\section{Simulation Study}
\label{sec:simu}

To validate our proposed approach, we conduct numerical experiments on the model formulated in Section~\ref{sec:arsonmodel}. For ease of visualisation, we restrict attention to a spatial domain $\mathcal{S} = [0,1]^2$ and adopt the scatter density
\begin{equation}
    k(\bm{s}|\bm{x}_i)
    =\frac{1}{2\pi\sigma^{2}}\exp\left[-\frac{1}{2\sigma^{2}}(\bm{s}-\bm{x}_i)^{\top}(\bm{s}-\bm{x}_i)\right].
    \label{e:GaussS}
\end{equation}
For the number of points in a cluster, we take a shifted Poisson distribution with expectation $1+\mu$ and $\mu>0$. We also specify a homogeneous Strauss prior on $\mathcal{S}^+ = [- 0.2, 1.2]^2$ with probability density function
\[
    P_X(\bm{\mathrm{x}})= C(\beta,\gamma)
    e^{\beta n(\bm{\mathrm{x}})}
    \prod_{1\leq k < l \leq n(\bm{\mathrm{x} })}
    \gamma^{1\{\|\bm{x}_{k}-\bm{l}_{k}\|<r\}},
\]
where $\beta>0$ and $r>0$ are the intensity parameter and the interaction range, respectively. 

We consider two scenarios in the experiments: one with $\mu = 5$ and $\sigma = 0.02$, yielding large, tight clusters that are easy to distinguish; the other with $\mu = 2$ and $\sigma = 0.05$, resulting in smaller, more diffuse clusters consisting of a few widely-spread points. In both scenarios, we set $\beta = 4$, $\gamma = 0.5$ and $r = 0.1$. To obtain realisations from the posterior distribution (\ref{e:posteriorfull}) of the complete model, we implement the reversible jump MCMC sampler from Section~\ref{sec:inference}. For moves that merge two clusters or re-assign offspring, we use a Gaussian kernel with standard deviation $2 \sigma$ as the weight function $w(\cdot|\cdot)$ in their proposal distributions. We initialise the Markov chain by letting each data point be its own cluster and propose all move types with equal probability. After a burn-in of $350,000$ steps, we subsample every $500$ steps to collect $1,000$ samples. 

\begin{figure}
\begin{center}
\includegraphics[width=0.97\textwidth]{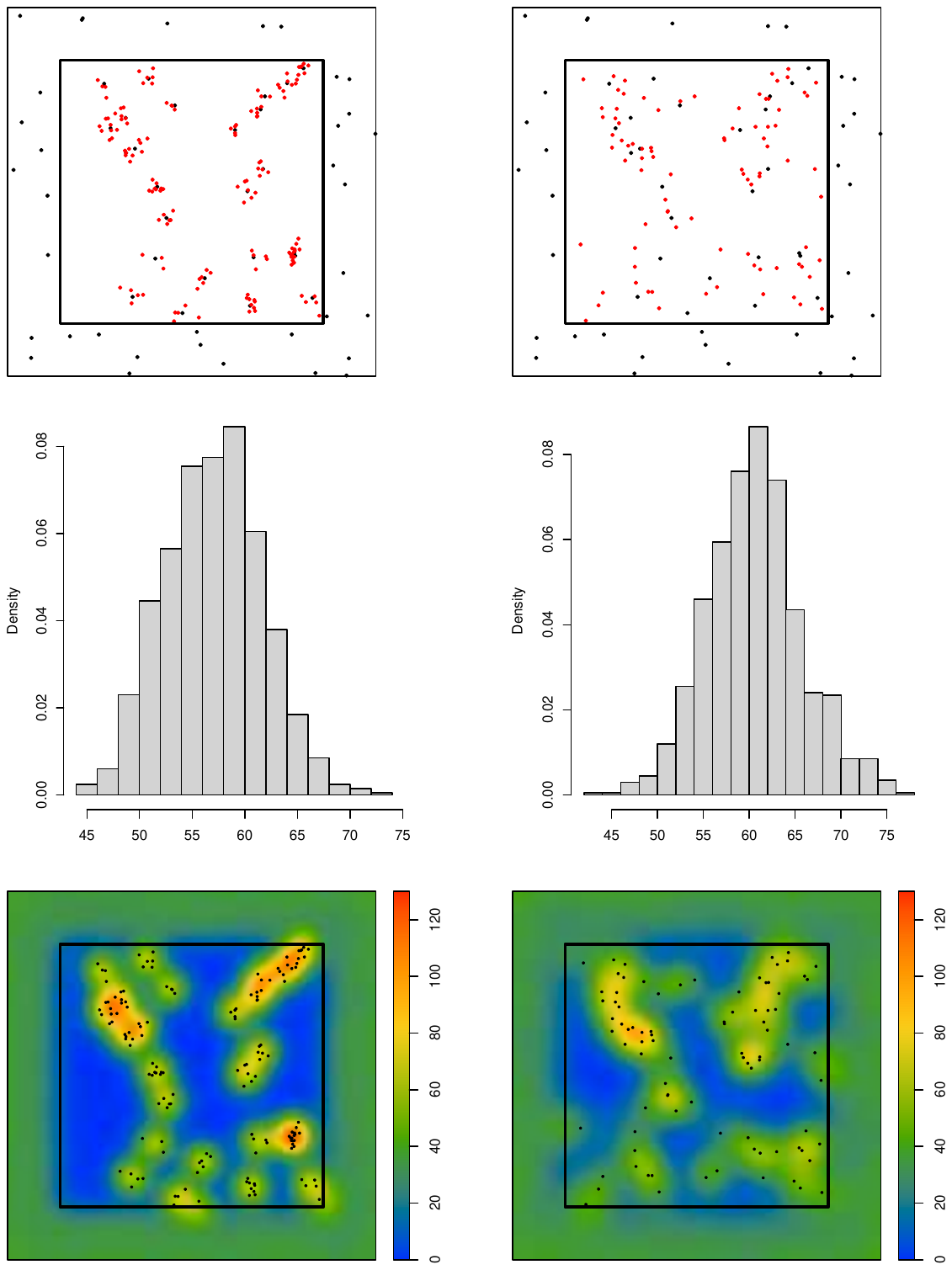}
\end{center}
\vspace{-3mm}
\caption{Top row: realisations of an independent cluster process in $[0,1]^2$ with parents drawn from a Strauss process with $\beta = 4$, $\gamma = 0.5$ and $R=0.1$ on $[-0.2, 1.2]^2$ and offspring according to a shifted-Poisson distribution with $\mu=5$ and $\sigma=0.02$ (left) and $\mu=2$ and $\sigma=0.05$ (right). Middle row: posterior histograms of the number of cluster centres. Bottom row: empirical posterior intensity surfaces.}
\label{fig:simu}
\end{figure}

Figure~\ref{fig:simu} summarises the simulation results. The top row shows two data patterns (red points) generated from the same set of cluster centres (black points). The left panel corresponds to $\mu=5$ and $\sigma = 0.02$, and the right panel to $\mu=2$ and $\sigma = 0.05$. Note that the latter produces more diffuse clusters, as expected. The middle row displays posterior histograms for the number of clusters. For larger, tighter clusters, the histogram is skewed to fewer parents, with variability driven mainly by those in $\mathcal{S}^+\setminus\mathcal{S}$. In the smaller, more diffuse case, greater uncertainty results in a wider spread of values along with a higher mean and median. In the bottom row, we plot slightly smoothed empirical posterior intensity surfaces using a Gaussian kernel with bandwidth $0.05$. Overall, in both scenarios, our proposed sampler successfully captures the regions where latent cluster centres are likely to lie. Since no covariate is included, inference relies primarily on the configuration of the offspring points. Compared with the right panel, the peaks on the left are higher and more localised because overlapping clusters create larger uncertainty about exact cluster centre locations. Furthermore, edge effects are handled appropriately: offspring points near the window boundary elevate the posterior intensity across the boundary, whereas an absence of points lowers it, with the effect gradually decreasing in distance. Although Figure~\ref{fig:simu} displays only intensity surfaces of the cluster centres, posterior information on the offspring assignment mapping is also available, for instance through the distribution of cluster sizes shown in Figure~\ref{fig:intensarson}.

\section{Application to Arson Fire Data}
\label{sec:arsondata}

To demonstrate the utility of the proposed method, we apply it to the real arson fire data, cf.\ Figure~\ref{fig:arsondata}. For the ground process, we rely on expert opinion from police investigations, and assume a hard-core Strauss prior with $\gamma = 0$, $r_s = 3$ km and $r_t = 2$ days. We incorporate population as a covariate by defining $\bm{z}(\bm{x}) = [1, z(\bm{x})/1000]$, where $z(\bm{x})$ is the number of residents in the $0.5$ km $\times$ $0.5$ km area box containing $\bm{x}$, averaged over the years 2004--2019, cf.\ the left panel of Figure~\ref{fig:covariate}. Since the resident information is only available for boxes that intersect Twente, we set the spatial component of $\mathcal{S}^+$ equal to the dilation of Twente by a ball of radius $0.5$ km. Moreover, we measure time in days and take January 1st, 2017 as day zero. Consequently, the temporal range of $\mathcal{S}$ is $[0, 1825]$, which we expand to $[-2, 1827]$ for $\mathcal{S}^+$. 

In contrast to the set-up in Section~\ref{sec:simu}, the parameters $\bm{\beta}$, $\mu, \sigma_s$ and $\sigma_t$ are unknown and must be estimated. Since we are in a situation with incomplete data, we use the expectation-maximisation (EM) algorithm  \citep{Dempetal77,HongShel22}. For computational efficiency, we make two approximations. First, because the violations of the hard-core distance are rare, the likelihood of the ground process can be approximated well by its pseudo-likelihood. Second, for parents inside $\mathcal{S}$ and sufficiently away from the boundary, their integrated kernel densities over $\mathcal{S}$ are close to one. To obtain good initial values, as introduced in Section~\ref{sec:arsonmodel}, we fit a shifted-Poisson distribution to the cluster counts identified in police records, yielding $\mu = 0.24$, and an inhomogeneous Poisson process to the locations of cluster centres to obtain $\bm{\beta} = (-10.4, 2.5)$.
For the standard deviations of the scatter distribution, no prior information is available. Hence, we run the EM algorithm from several initial values, all of which converge to the same estimates. We implement 30 EM iterations starting from an initial burn-in of 150,000 steps, collecting 100 samples by sub-sampling every 200 steps for each expectation step. After every parameter update in the M-step, we discarded another 1,000 burn-in steps before collecting samples for the next E-step. This gives $\hat{\bm{\beta}} = (-10.9, 3.0)$, $\hat{\mu}  = 0.24$, $\hat{\sigma}_s^2 = 0.24$ and $\hat{\sigma}_t^2 = 0.27$. 

Fixing the parameters at their EM estimates, we then run the reversible jump MCMC sampler to explore the posterior distribution. Note that the merge and split moves are hardly accepted under such values for these parameters, as most uncertainty arises from the exact location of cluster centres and from latent centres near the boundary of Twente. To improve sampling efficiency, we omit the merge and split moves and set the selection probabilities to $1/3$ for shifting the location of a cluster centre, to $1/6$ for switching the cluster label of an offspring point and to $1/4$ each for adding or deleting a cluster at the boundary. For the weight function $w(\cdot|\cdot)$ in the proposal distribution of the shift move, we use a Gaussian kernel with spatial and temporal standard deviations both equal to $0.25$. After an additional burn-in of $1,000$ iterations, we subsample every $200$ steps to collect $1,000$ posterior samples.  

\begin{figure}[!htb]
\begin{center}
\includegraphics[width=0.92\textwidth]{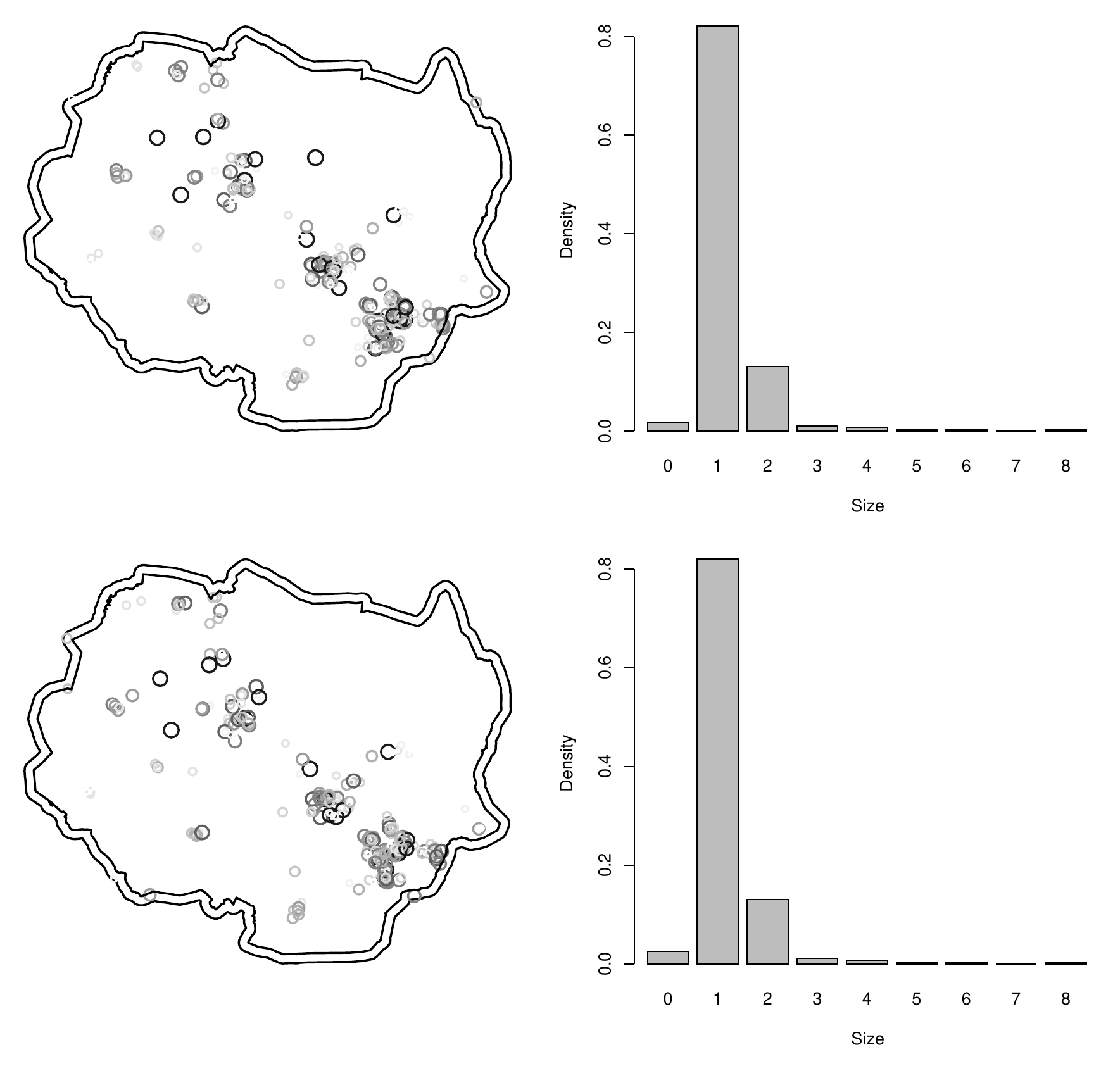}
\end{center}
\caption{Two realisations of latent arson activity centres in Twente dilated by a
ball of radius $0.5$ km (left) alongside their cluster size distributions (right). Parents follow a hard-core Strauss
process with  $\beta = 3.0$, $\beta_0 = -10.9$, $r_s = 3$ km,
$r_t = 2$ days, and offspring a shifted-Poisson distribution with $\mu = 0.24$, $\sigma_s^2 = 0.24 $ and $\sigma_t^2 = 0.27 $. 
 Time runs from 
2017 (small, light grey rings) to 2021 (large, black rings), with a two-day margin on both sides. 
}
\label{fig:posteriorarson}
\end{figure}

\begin{figure}
\begin{center}
\includegraphics[width = 0.952\textwidth]{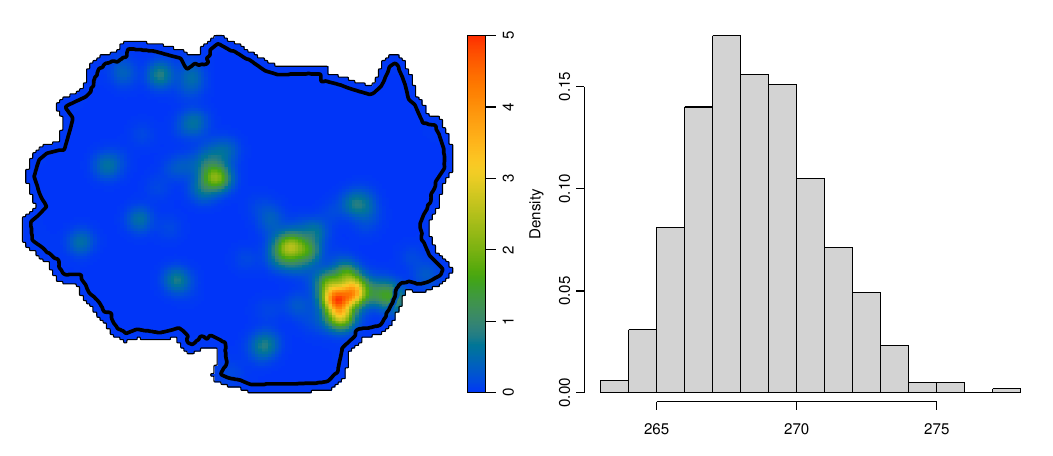}
\end{center}
\caption{Empirical posterior intensity surface of
the spatial projection of arson activity centres  (left) and probability mass function
of the total number of centres
in $\mathcal{S}^+$ (right). The intensity is reported per square km.}
\label{fig:intensarson}
\end{figure}

Figures~\ref{fig:posteriorarson} and \ref{fig:intensarson} summarise the final inference of the latent states. Specifically, Figure~\ref{fig:posteriorarson} displays two posterior realisations of latent arson activity centres alongside their cluster size distributions, with larger, darker rings indicating more recent centres. Over $80$ percent of the clusters consist of a single fire, in close agreement with those identified by the police, cf.\ the right panel of Figure~\ref{fig:arsondata}. Note that the sampled posterior distributions of cluster sizes exhibit a mass at zero because some clusters located near the boundary of Twente do not have any offspring point within Twente. To obtain the empirical posterior intensity surface shown in the left panel of Figure~\ref{fig:intensarson}, we project the sampled cluster centres onto the spatial domain, aggregating over time. As in Section~\ref{sec:simu}, we then smooth their locations using a Gaussian kernel with bandwidth $1$ km. Overall, the background arson intensity is low in Twente, with pronounced peaks in Enschede, a city in the southeast and, to a less degree, in other towns along the diagonal of the region. The right panel of Figure~\ref{fig:intensarson} plots the empirical posterior probability mass function for the total number of arson activity centres in $\mathcal{S}^+$, which is slightly skewed with most probability mass concentrated between 260 and 275. If we restrict attention to the first two days of the new year, the posterior probability is $0.867$ for zero fire, $0.126$ for one fire and $0.007$ for two fires, indicating that three or more arson attacks are virtually impossible. From an operational perspective, the spatial risk map of activity centres and the short-term fire count forecasts offer actionable guidance for fire services: the former illustrates high-hazard areas, enabling targeted deployment of prevention or rescue resources, while the latter help monitor the emerging flare-ups, flag unusually large clusters and assess their potential impact.

%

\section{Conclusion}
\label{sec:conclude}

In this paper, we proposed an empirical Bayesian approach for inferring the latent states in independent cluster processes whose ground processes and mark kernels are non-Poisson. The framework was motivated by a case study on arson fire prediction, where fire incidents occur in clusters driven by latent arsonist activities. A repulsive Strauss process was employed to model these activity centres, and a shifted-Poisson number of offspring points  with spatial and temporal Gaussian kernels was used to generate actual fire incidents within each cluster. We developed a reversible jump MCMC sampler with tailored-made moves to sample from the posterior distribution of the complete model, and validated the effectiveness of the proposed approach through simulation and an application to the fire data. It is worth emphasising that our framework offers substantial flexibility with respect to ground processes and mark kernels, accommodating a variety of structures as long as they can be expressed by probability density functions that are available in closed form up to normalisation. From a practical point of view, the approach accurately predicts arson risk and can further be used for monitoring and forecasting.

For future work, note that independent cluster processes still assume conditional independence among  clusters of offspring points given their centres. An important extension is therefore  to study more general hierarchical models in which sibling clusters may be mutually dependent.

\section*{Acknowledgements}

This work was funded by the Dutch Research Council (NWO) through the project `Data Driven Risk Management for Fire Services' (18004). Lu was also supported by an ERCIM Alain Bensoussan Fellowship. We thank Paul Visscher from the Twente Fire Brigade for data and expert knowledge and Maurits de Graaf for helpful discussions.

\end{document}